\documentclass{article}

\usepackage{arxiv}

\usepackage[utf8]{inputenc} 
\usepackage[T1]{fontenc}    
\usepackage{hyperref}       
\usepackage{url}            
\usepackage{booktabs}       
\usepackage{amsfonts}       
\usepackage{nicefrac}       
\usepackage{microtype}      
\usepackage{lipsum}		
\usepackage{graphicx}
\usepackage{natbib}
\usepackage{doi}

\title{Three tests for  physically admissible nonlinear electromagnetic sources to the Einstein equations}

\author{ \href{https://orcid.org/0009-0006-9671-3719}{\includegraphics[scale=0.06]{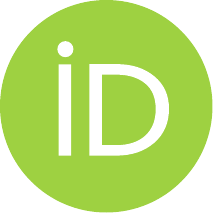}\hspace{1mm}Alfonso S.~Acevedo}\\
Physics Department\\
Cinvestav\\
Mexico City, 07360\\
\texttt{alfonso.acevedo@cinvestav.mx} \\
\And
\href{https://orcid.org/0000-0002-1237-7134}{\includegraphics[scale=0.06]{orcid.pdf}\hspace{1mm}Nora ~Breton} \\
Physics Department\\
Cinvestav\\
Mexico City, 07360 \\
\texttt{nora.breton@cinvestav.mx} \\
}

\renewcommand{\shorttitle}{}
\usepackage{graphicx}%
\usepackage{multirow}%
\usepackage{amsmath,amssymb,amsfonts}%
\usepackage{gensymb, upgreek, siunitx}
\usepackage{amsthm}%
\usepackage{mathrsfs}%
\usepackage[title]{appendix}%
\usepackage{xcolor}%
\usepackage{textcomp}%
\usepackage{manyfoot}%
\usepackage{booktabs}%
\usepackage{algorithm}%
\usepackage{algorithmicx}%
\usepackage{algpseudocode}%
\usepackage{listings}%
\usepackage{lmodern}
\usepackage{kpfonts}
\hypersetup{
pdftitle={Three tests for  physically admissible nonlinear electromagnetic sources to the Einstein equations},
pdfsubject={gr-qc},
pdfauthor={Alfonso S. Acevedo, N. Breton},
pdfkeywords={Non Linear Electrodynamics, Spherical Symmetric Metrics, Black Boles, Regular Black Holes},
}

\begin{document}

\maketitle

\begin{abstract}
We analyse the physical consistency of nonlinear electrodynamics minimally coupled to a scalar field as the source of static spherically symmetric spacetimes. In addition to the widely used energy conditions  we propose three tests to assert if a given source to the Einstein equations is physically congruent. 
These are: the finiteness of the Komar mass, the electromagnetic weak field limit,  and the absence of birefringence in the Maxwell limit. Demanding these physical behaviour impose constraints on the metric functions as well as on the matter fields. The tests are applied to the recently proposed black bounce (BB) metric and to the Hayward regular black hole. The considered examples fail to satisfy at least one of these consistency requirements.
Finally, with the aim to alleviate the finiteness of the Komar mass we consider a non asymptotically flat spacetime by introducing the cosmological constant to the black bounce metric. Then we prove that this geometry (BB) is incompatible with the existence of a cosmological constant.
\end{abstract}



\maketitle
\section{Introduction}\label{sec1}
General Relativity is by now the most successful theory of gravity. In this context the black hole (BH) singularity is a flaw that has motivated much effort to be solved or at least to alleviate this shortcoming.   
Mechanisms generating regular black-hole static and spherically symmetric geometries have been proposed since the work by Bardeen \cite{Bardeen}.  In Hayward-like constructions \cite{Hywrd}, regularity is achieved by modifying the metric functions $g_{tt}$ and $g_{rr}$. 
Recently,   proposals for a black-bounce (BB) \cite{SiVi, SiVi1, LoSiVi, LoRoSi, BroFa, BroMeli,MaFra,RKKT,FraLiMSV} have emerged, in which the central singularity is replaced by a smooth bouncing geometry through the introduction of an additional length scale in the radial sector of the metric. As a consequence, the areal radius never vanishes, preventing the appearance of the black hole singularity. Depending on the values of the parameters, these geometries continuously interpolate between black holes and traversable wormholes while preserving spherical symmetry and a relatively simple metric structure.
\\
Although these approaches differ geometrically, they share a common feature: the matter sector can be  effectively reconstructed from the spacetime geometry through Einstein's equations. The proposed source consists of a nonlinear electromagnetic field with Lagrangian $L(F)$ that depends on the electromagnetic invariant $F$,  minimally coupled to a scalar field $\Theta$ with a self-interaction potential $V(\Theta)$. 

A wide used source to regularize black holes has been nonlinear electrodynamics (NLED), see for instance
\cite{Pedro2023}.
Nonlinear behaviour in electromagnetic phenomena  arises in the presence of fields of high intensities, of the order of the Schwinger field. Nonlinear electromagnetic theories
have been extensively studied in recent decades \cite{Aabound, JEllis,PNiau}. It extends Maxwell's theory by introducing self-interaction of the electromagnetic field motivated by singularity resolution, quantum corrections, or symmetry principles. Lorentz- and gauge-invariant NLE theories were systematically classified by Pleba\'nski \cite{Pleb, Pleban2}, while Boillat \cite{Boillat} established the propagation laws for photons and charged particles, revealing the anisotropic propagation of wavefronts in theories described by arbitrary nonlinear functions of the electromagnetic invariants.
\\
Although Einstein's equations always admit a reconstructed matter sector for static spherically symmetric metrics, additional physical requirements—such as the recovery of the Maxwell limit in the weak field limit, the absence of spurious birefringence in the same weak field limit, and the finiteness of global charges are necessary specifications for   physically meaningful models.\\
In this work, we adopt the viewpoint that the reconstruction of the matter sector from a prescribed geometry provides a versatile framework for generating nonlinear electrodynamics models. However, mathematical consistency with Einstein's equations does not necessarily imply physical viability. We therefore investigate additional restrictions that reconstructed NLE models must satisfy in order to be regarded as physically acceptable. In particular, we demand the recovery of Maxwell electrodynamics in the weak-field limit, the absence of spurious nonlinear effects (birefringence) in the linear regime, and the correct definition of the spacetime global charges, in addition to the null and weak energy conditions.
\\
Within this framework, black-bounce \cite{SiVi} and Hayward-like \cite{Hywrd} geometries provide representative test cases for assessing the consistency of the reconstruction procedure. Rather than focusing exclusively on the regularity of the geometry, our analysis examines whether the corresponding nonlinear electromagnetic sector satisfies these physical consistency criteria.
\newline
This article is organized as follows:
\newline
In Section \ref{sect2},
we briefly introduce the static spherically symmetric (SSS) metric, its Ricci and Kretschmann curvature invariants and the geodesic structure. Then  we introduce the action with the scalar and NLE fields to source the SSS regular metric.
In Section \ref{sect3} the null and weak energy conditions are presented, as well as the requirements imposed on the metric functions for their fulfilment. 
Another criterion is the Komar Mass whose value must be finite to have a well behaved theory. Then by evaluating the asymptotic limit of the NLED sources we conclude the section  exploit the phenomenon of birefringence to introduce a function, $\mu(r)$, that quantifies the NLED modification of light propagation from its counterpart in linear Maxwell electrodynamics. This quantity will be a key filter to identify a theory with a linearly electromagnetic limit.
\newline
In Section \ref{sect4}, we apply the three tests to representative examples: The Hayward regular black hole and the black bounce (BB). The diagnostics previously introduced  are used to assess physical viability with particular emphasis on recovery of the Maxwell limit. In Section \ref{sect5} we demonstrate that the BB geometry is incompatible with the introduction of the cosmological constant. Finally, conclusions are presented.
\section{The  metric and the sources}\label{sect2}

\subsection{The metric}
Consider the static spherically symmetric (SSS) metric in  coordinates  $x^{\alpha}=[t,r,\theta, \varphi], \quad \alpha= 0,1,2,3.$
\begin{equation}
ds^2 = -A(r)dt^2+ B(r)dr^2 + \Xi(r)^2 \left( d\theta^2 + \sin^2\theta d\varphi^2\right),
\label{spff}
\end{equation}
where $A(r)$, $B(r)$ and $\Xi(r)$ are arbitrary functions on the radial coordinate $r$; our signature is $(-+++)$.
The idea in this metric is to write down the matter components, scalar field and electromagnetic Lagrangian, in terms of the metric components $A(r), \quad B(r) $ and $ \Xi(r)$, to impose physically reasonable conditions.
\subsubsection{Curvature Scalars}
Curvature scalars, such as the Ricci scalar $R=R^{\alpha \beta}R_{\alpha \beta}$ or the Kretschmann scalar $K=R^{\alpha \beta\gamma \delta}R_{\alpha \beta\gamma \delta}$, are important because they provide coordinate-independent, invariant information about the geometry of spacetime and they can reveal whether a singularity is physical or merely due to coordinates. For the metric (\ref{spff}), denoting $f^{\prime}= df/dr$,  these scalars are
\begin{subequations}    
\begin{align}
R & =-\frac{2 A''\Xi^2+8 \Xi'' A\Xi +4 A \left(\Xi'\right)^2 +4 \Xi \Xi' A'}{2 A B \Xi^2} +\frac{4AB'\Xi\Xi' +A'B' \Xi^2 }{2 A B^2 \Xi^2}+\frac{ \Xi^2 \left(A'\right)^2 }{2 A^2 B \Xi^2}+\frac{2 }{\Xi^2},\\
K &=\frac{{\left(-2A''AB +\left(A'\right)^2B + A'B'A \right)}^2}{4 A^4 B^4}+\frac{2 \left(\Xi' \right)^2 \left(A'\right)^2}{\Xi A^2 B^2}+\frac{2 {\left(-2 \Xi''B + \Xi'  B'\right)}^2}{\Xi^2 B^4}+\frac{4 \left(B-\left(\Xi'\right)^2\right)^2}{\Xi^4 B^2}.
\end{align}
\label{R_Kret}
\end{subequations}
This structure implies that to regularize a black hole the zeroes of the metric functions $A(r)$, $B(r)$ and $\Xi(r)$ should be eliminated. Regularization schemes, such as the black-bounce approach, seek to remove these singularities by replacing the central singularity with a regular geometry.
This procedure has a wide application to build a field source, see for instance, \cite{TrasWormH,Ellis-BWormH,KGravity}. 

\subsubsection{Geodesics}
The  metric (\ref{spff}) possesses two symmetries related with the time translation and the rotation respect the azimuthal angle, and thus we have two Killing vectors associated to the conservation of the energy $E$ and angular momentum $L$ of a test particle
\begin{equation*}
(K_t)_\mu \dot{x}^\mu= A(r) \dot{t} = E, \;\;\; (K_\varphi)_\mu \dot{x}^\mu = \Xi(r)^2\sin^2\theta \dot{\varphi} = \ell,
\end{equation*}
where the dot means derivative w.r.t. an affine parameter.

Besides the Killing vectors and the scale invariance, 
$g_{\mu \nu}\dot{x}^\mu\dot{x}^\nu  = - m^2,$, where $m$ is the test particle mass,
the metric (\ref{spff}) has one Killing tensor $K_{\alpha \beta}$ \cite{Btt}, and by contracting it with the 4-velocities of the test particle the Carter constant $C$ can be derived,  $K_{\alpha \beta} \Dot{x}^\alpha \Dot{x}^\beta = C$. This fourth constant allows the determination of the first integrals of $\dot{r}$ and $\dot{\theta}$,
\begin{align}
\dot{r}^2 & =  -\frac{m^2}{B(r)} + \frac{C}{B(r)\Xi(r)^2} + \frac{E^2}{A(r)B(r)}, \nonumber\\
\dot{\theta}^2 & =  - \frac{C}{\Xi(r)^4} - \frac{\ell^2}{\Xi(r)^4\sin^2\theta}.
\label{upq}
\end{align}
For photons or light rays we set $m=0$.

Additionally, for the electromagnetic source we consider only the electric field, with the nonvanishing component  $F^{rt}$ and invariant $F$ given, respectively,  by
\begin{align}
F^{01} & = - F^{10}= F^{tr}= \frac{Q_e}{ 2L_{F}AB \Xi^2}, \\
F & = \frac1{4} F_{\mu \nu} F^{\mu \nu}=- \frac{Q_e^2}{2AB L_F^2 \Xi^4}. 
\label{el_field}
\end{align}
where $L_{F}$ is the derivative of the Lagrangian w. r. t. the electromagnetic invariant $F$; and  $F_{\mu \nu}= \partial_{\mu} A_{\nu} - \partial_{\nu} A_{\mu}$, $A_{\mu}$ is the electromagnetic four-potential. 
\subsection{The sources and field equations}
As sources of SSS metric,  a scalar field and a nonlinear electromagnetic field have been considered in  the action introduced in \cite{Rodriges} 
\begin{equation}
S=\int \sqrt{-g}\; 
\left[ \frac{R}2
+\epsilon g^{\mu\nu}\partial_\mu\Theta\partial_\nu\Theta
-V(\Theta) -L(F) \right] d^4x,
\label{action}
\end{equation}
where $g$ is the determinant of the metric $g_{\mu \nu}$; $\Theta$ is the scalar field and  $V(\Theta)$ is the scalar field potential; $\epsilon=\pm 1$ allows for either a canonical scalar field ($+$) or a ghost scalar field ($-$). The electromagnetic Lagrangian $L(F)$ is assumed to be an arbitrary function of the electromagnetic invariant $F=F_{\mu \nu} F^{\mu \nu}/4$, thus incorporating nonlinear corrections to Maxwell electrodynamics.
\newline
The variation of the action results in the equations for the electromagnetic field 
\begin{equation}
\nabla_\mu[L_F F^{\mu\nu}] = 0.
\label{LFeq}
\end{equation}

For the scalar field we obtain
\begin{equation}
2\epsilon  \nabla_\mu  \nabla^\mu \Theta = - \frac{dV(\Theta)}{d\Theta},
\end{equation}
and the Einstein equations
\begin{equation}
G_{\mu\nu} = R_{\mu\nu} - \frac12g_{\mu\nu}R = T_{\mu\nu}= (T^{\Theta}_{\mu \nu} + T^{EM}_{\mu\nu}),
 \end{equation}
where $T^{\Theta}_{\mu \nu}$ and $T^{EM}_{\mu\nu}$ correspond to the scalar and electromagnetic stress-energy tensors, respectively, 
\begin{subequations}
\begin{align}    
T^{\Theta}_{\mu \nu} &= 2\epsilon\partial_\mu\Theta\partial_\nu\Theta-g_{\mu\nu}(\epsilon\partial^\alpha\Theta\partial_\alpha\Theta-V(\Theta)), \\ T^{EM}_{\mu\nu} & = g_{\mu\nu}L(F) - L_FF_{\mu \alpha}F_\nu^{\;\alpha}.
\label{Ts}
\end{align}
\end{subequations}
Note that the trace of the 
stress-energy tensor is nonvanishing,
\begin{equation}
T=T^\mu_\mu= -2 \epsilon\partial^\alpha\Theta\partial_\alpha\Theta + 4V(\Theta) + 4L-4L_FF.
\label{Traza}
\end{equation}
In case $L(F)=F$ Maxwell electrodynamics is recovered, with $(T^{EM})_{\nu}{}^{\nu}=0$.
\newline
For the  spherical symmetry, it is convenient to consider $\Theta= \Theta (r)$.
The unknown functions  $\Theta$,  $V(\Theta)$, $L$ and $L_F$ in terms of the metric functions $A(r) $, $ B(r)$ and $\Xi (r)$ are given by \cite{Alencar}
\begin{subequations}
\begin{align}
\Theta'(r) &= \sqrt{\frac{-2AB\Xi'' + \Xi'\left(AB \right)'}{2\epsilon\Xi AB}},\\
\frac{dV(r)}{dr} & = - \Theta'(r)\frac{ 2\epsilon}{(AB)^{1/2}\Xi^2} \partial_r \left[(A/B)^{1/2}\Xi^2 \partial_r\Theta\right], \\
L(r) & = -V(r) + \frac{2A''AB\Xi - \Xi A'(AB)' +4 AA'\Xi'B}{4\Xi A^2B^2}, \\
L_F(r) &= -\frac{4AB Q_e^2}{\Xi^2 \left[ 2A''AB\Xi^2 +4A^2B^2 - 4A^2B(\Xi'^2 + \Xi'' \Xi) - A'(AB)'\Xi^2  +2A(AB)'\Xi \Xi'\right] }, 
\end{align}

\label{VLLf}
\end{subequations}
Note that the areal function $\Xi(r)$ is important for the structure of the  scalar field and its potential $V(\Theta)$.  In case $\Xi(r)=r$ and $A(r)B(r)=$constant then no scalar field is needed as a source ($\Theta=$const and $V(\Theta)=$const) and only NLED is able to generate a regular SSS geometry.
\newline
We examine whether these constructions producing  regular spacetime satisfy the consistency conditions within the NLED framework considered in this work.
\section{The tests for acceptable sourcing}\label{sect3}

Usually, a source can be found for a given geometry, however, the proposed matter is not always physically reasonable. At least we must show that it obeys sensible energy conditions. To this end, we start by analysing the restrictions that the null and weak energy conditions impose to the metric functions in (\ref{spff}).
\newline
\subsection{Weak and Null energy conditions.}
Energy conditions are established with respect to an observer with four velocity $u^{\mu}$,
The weak energy condition (WEC) $T_{\mu\nu}u^\mu u^\nu \ge0$, with $u^{\mu}$ being timelike, refers to the positivity of the energy density as measured by any observer;  while the null energy condition (NEC) $T_{\mu\nu}u^\mu u^\nu \ge0$, with $k^{\mu}$ being a null vector, establishes the positivity of the energy density plus a pressure, $\rho + p \ge 0$.\\

The 4-velocity of a test particle of mass $m$ in (\ref{spff}),
as derived from Eqs.(\ref{upq}), is
\begin{equation}    
u^{\mu} = \left( -\frac{E}{A(r)},\;\;\sqrt{\frac{-\Xi^2Am^2+E^2\Xi^2+CA}{\Xi^2AB}},\;\; \frac{\sqrt{-C\sin^2\theta-\ell^2}}{\Xi^2 \sin\theta}, \;\; \frac{\ell}{\Xi^2\sin^2\theta}  \right),
\end{equation}
where $E$, $L$ are the energy at infinity and the angular momentum of the test particle, and being $C$ the Carter constant.
Contracting with $T_{\mu\nu}$ we obtain that WEC amounts to 
\begin{equation}
\begin{split}
T_{\mu\nu}u^\mu u^\nu = &-\frac{ \Xi \left(2 E^2 \Xi^2+C A\right) \Xi''+A(C-m^2\Xi^2)(B-\Xi'^2) }{AB\Xi^4}  \\
&\;\;\;+ \frac{\left(\left(2 E^2  \Xi^2+C A\right)\left(AB\right)' -2 A  B A' m^2 \Xi^2\right) \Xi'}{2A^2B^2\Xi^3} \\
&  \;\;\;+ \frac{ CA'(AB)' -2 C A'' A B}{4A^2B^2\Xi^2} \ge 0.
\label{EnerCon}
\end{split}
\end{equation}
For $m\not=0$ we obtain the restriction from WEC and  setting $m = 0$ we obtain NEC.
\newline
The energy conditions can also be expressed in terms of the scalar and EM fields. The $T_{\mu}^{\nu}$ components are

\begin{subequations}
\begin{align}
T_t^t &:=\rho= -(\epsilon\partial^\alpha\Theta\partial_\alpha\Theta-V)+L - 2L_FF, \\
T_r^r & :=p_r= (\epsilon\partial^\alpha\Theta\partial_\alpha\Theta+V)+L - 2L_FF = 2\epsilon\partial^\alpha\Theta\partial_\alpha\Theta+\rho, \\
T_{\theta}^{\theta } & = T_{\varphi}^{\varphi} :=p_j= -(\epsilon\partial^\alpha\Theta\partial_\alpha\Theta-V)+ L = 2L_F +\rho,\; \text{$j=\theta,\varphi$}.
 \end{align}
\end{subequations} 
Then the restrictions for  fulfilling  
 WEC: $\rho\ge 0$, $\;\rho + p_i \ge 0$ amount to
\begin{subequations}    
\begin{align}
&-(\epsilon\partial^\alpha\Theta\partial_\alpha\Theta-V)+L - 2L_FF\ge0,\\
&{}(V+L - 2L_FF) \ge 0, \\
&-(\epsilon\partial^\alpha\Theta\partial_\alpha\Theta-V)+L - L_{F}F \ge 0,
\label{EnConds}
\end{align}
\end{subequations} 
While NEC is: $\rho+p_i\ge 0$, $\;i=r,\theta, \phi$; in terms of the sources NEC implies 
inequalities (\ref{EnConds}). Then the fulfilment of WEC implies NEC.
These relations can be tested once we have one specific model.
While they constrain the stress-energy tensor, they do not ensure the recovery of the correct electromagnetic linear limit or the appropriate global properties of the spacetime. We therefore propose an additional set of consistency tests to discriminate between physically viable and non-viable source matter. Moreover, to evade the singularity theorems for any regular solution within GR, the null energy conditions should be violated at least in some region of the radial coordinate.
\subsection{Komar Mass}
Global charges are important because they describe total conserved physical quantities associated to symmetries of a given spacetime through generalized versions of Noether’s theorem. The meaningful conserved quantities are usually defined globally, for example, at spatial infinity or null infinity, rather than in a local region. The most well  known  are timelike symmetry  associated with energy conservation, while rotational symmetry leads to the conservation of angular momentum.  Global charges are used in the absence of local gravitational energy density, as there is no unique local definition of gravitational energy. \newline
Komar Charges are given by \cite{Wald}
\begin{equation*} \textbf{K}[K^\mu] = -\frac1{8\pi} \oint_s \nabla^\mu K^\nu d S_{\mu \nu}
\end{equation*}
Where $K^\mu$ is a Killing vector.
If the Killing vector is related to the time translation $K^\mu \rightarrow (1,0,0,0)$, the integral give us the quantity known as the Komar Mass. Note that the differential element may be reduced as $d S_{\mu \nu} = \sqrt{\gamma^{(2)}}n_\mu \sigma_\nu d\Omega $, where $\gamma^{(2)}$ is the determinant of the integration hypersurfaces, i.e. a sphere where the areal function is $\Xi(r)^2$, so that $\sqrt{\gamma^{(2)}} =\Xi(r)^2 \sin\theta$. We take the  vectors $n$ and $\sigma$  normal to the sphere as
\begin{equation*}
 n_t = \sqrt{-g_{tt}}, \quad \sigma_r= \sqrt{g_{rr}},
\end{equation*}
they fulfil $n^\mu n_\mu = -1$; and $\sigma^\mu \sigma_\mu = 1$. Besides, $n_\mu \sigma_\nu\nabla^\mu K^\nu = n_{[\mu} \sigma_{\nu]}\nabla^\mu K^\nu= -\nabla^tK^r$. Such that the Killing equation 
\begin{equation*}\nabla^\mu K^\nu = g^{\mu \alpha}\nabla_\alpha K^\nu = g^{\mu \alpha}(\partial_\alpha K^\nu + \Gamma_{\alpha \beta}^\nu K^\beta) = g^{\mu \alpha}\Gamma_{\alpha \beta}^\nu K^\beta = g^{\mu \alpha}\Gamma_{\alpha t}^\nu K^t
\end{equation*}
because $K^\mu = \delta^\mu_t$, then $\nabla^tK^r = g^{t t}\Gamma_{t t}^r$, and 
\begin{equation*}
g^{t t}\Gamma_{t t}^r =  g^{t t}\frac{g^{r \lambda}}2\left[g_{\lambda t, t} + g_{t \lambda, t} - g_{tt, \lambda} \right] = - g^{t t}\frac{g^{r r}}2 g_{tt, r}
\end{equation*}
Finally, the Komar integral associated to time symmetry amounts to
\begin{equation*} \textbf{K}[K^t]= -\frac1{8\pi}\int_{s^2} \left[ g^{t t}\frac{g^{r r}}2   g_{tt, r} \Xi(r)^2 \right] \sin\theta d\theta d\varphi.
\end{equation*}
The integral renders a constant if the term in square brackets in the integrand has the specific dependence on $r$ 
\begin{equation}
g^{t t}\frac{g^{r r}}2   g_{tt, r} \Xi(r)^2 = {\rm cte},
\label{KM1}
\end{equation}
or in terms of the metric functions in (\ref{spff})
\begin{equation}
\frac{A(r)' \Xi(r)^2}{2 A(r) B(r)} = {\rm cte}.
\label{Kmassrestr}
\end{equation}
 Consider a general areal function $\Xi(r)$, if the spacetime is such that $A=B^{-1}$, the previous equation reduces to
\begin{equation*}
A(r)' \Xi(r)^2 =  {\rm cte},
\end{equation*}
that restricts $A(r)$ to be of the form
\begin{equation}
A(r)=\int \frac{C_1}{\Xi(r)^2}dr.    
\end{equation}

Consider that $\Xi(r)=\sqrt{r^2+l^2}$,  then
\begin{equation*}
A(r) = \frac{C_1}{l}\tan^{-1}\left(\frac{r}{l}\right) + C_2,
\end{equation*}
$0<l$ is assumed.  While in the simplest case $\Xi(r)=r$
\begin{equation*}
A(r)=-\frac{C_1}{r}+C_2
\end{equation*}
where $C_1$ $C_2$ are constants.
\newline
Therefore, the test with the finiteness of the Komar mass can be settled as:
to have a well-defined Komar mass it is necessary to restrict the radial functions, $A(r), B(r)$and  the areal function $\Xi(r)$ such that they fulfil Eq. (\ref{Kmassrestr}).
Alternatively, using the Komar mass expression in terms of the energy-momentum tensor
constraints on matter can be obtained,

\begin{equation}
M_{K}= \int_{S} (2T_{\mu \nu}-T g_{\mu \nu}) \xi^{\mu} n^{\nu}dV,    
\end{equation}
where $dV$ is the differential volume element in   3-dimensional space.
In terms of the electromagnetic and scalar fields,
\begin{equation*}
M_{K}= \int_{S} \left(4\epsilon\partial_\mu\Theta\partial_\nu\Theta-2g_{\mu\nu}\epsilon\partial^\alpha\Theta\partial_\alpha\Theta- 2g_{\mu\nu}L - 2L_FF_{\mu \alpha}F_\nu^{\;\alpha}+4L_FF g_{\mu \nu}\right) \xi^{\mu} n^{\nu}dV.    
\end{equation*}
Considering $\xi^{\mu}$ and $n^{\nu}$ as timelike, $\xi^{\mu}= \delta^{\mu}_{t}$, $n^{\nu}= \delta^{\mu}_{t}$,
\begin{equation}
M_{K} = -2\int_{S} \left(\epsilon\partial^\alpha\Theta\partial_\alpha\Theta + L \right) g_{tt}\xi^{t} n^{t}dV,    
\end{equation}
and this integral should be finite evaluated at a 2D surface $S$ at infinity.\newline
The Komar angular momentum (spin) and the conserved electric charge do not provide  additional criteria: the spin is irrelevant in this (static) case and the conservation of the electric charge is redundant.
\subsection{The linear electromagnetic asymptotic limit}

A fundamental  requirement for the consistency of the NLED sources used in the reconstruction procedure is the recovery of the corresponding linear electromagnetic solution in the limit of weak electromagnetic field. The regularized metric must converge to its linear electromagnetic counterpart, namely Reissner-Nordstr{\"o}m (RN) spacetime. In other words,  the nonlinear matter sources introduced to generate the SSS spacetime should vanish so that the electrovacuum Einstein--Maxwell solution is recovered. Consequently, an observer located sufficiently far from the compact object would not be able to distinguish between the modified geometry and its linear electromagnetic counterpart.
\newline

Consider $A(r)B(r)=f(r)$,  far away, at $r>>1$ we should recover the asymptotic flatness $f=1$. We therefore evaluate the matter sources in this limit of the metric to verify that the nonlinear sector consistently reduces to Maxwell electrodynamics and that no additional fields survive. Substituting  $A(r)B(r)=f(r)$ and $\Xi (r)= r$ in Eqs. (\ref{VLLf}) 

\begin{subequations}
\begin{align}
\Theta'(r) & = \sqrt{\frac{f'}{2\epsilon r f}},\\
\frac{dV(r)}{dr} & =- \Theta'\frac{ 2\epsilon}{(f)^{1/2}r^2} \partial_r \left[Ar^2 \Theta' \right], \\
L(r) & = - V(r) + \frac{2A''r -A'f'r+ 4A'}{4rf},\\
L_F(r) &= -\frac{4 Q_e^2}{r^2 \left[ 2A''r^2 +4f - 4A - (A'r - 2A)f'r\right] }, 
\end{align}
\end{subequations}
In the case $A(r)B(r)=f=$const
\begin{subequations}
\begin{align}
\Theta'(r) &= \sqrt{\frac{f'}{2\epsilon r f}}= 0,\\
\frac{dV(r)}{dr} & =- \Theta'\frac{ 2\epsilon}{(f)^{1/2}r^2} \partial_r \left[Ar^2 \Theta'\right]= 0, \\
L(r) & = {\rm const}+ \frac{A''r + 2A'}{2r f},\\
L_F(r) &= - \frac{2 Q_e^2}{r^2 \left( A''r^2 +2f - 2A \right) },
\end{align}    
\end{subequations}
where we have considered the invariant for an electrically charged metric, Eq.(\ref{spff}) $F=-Q_e^2/(2ABL_{F}^2 \Xi^4)$ and $L_{F}= (dL/dr)(dr/dF)$.
The scalar field and its potential are constants that can be set to zero. 

For a solution that decays at infinity as RN, 
\begin{equation*}
A(r)= B^{-1}(r) \approx 1- \frac{2M}{r} + \frac{Q^2}{r^2},    
\end{equation*}
the electromagnetic Lagrangian
\begin{subequations}
\begin{align}
L(r) &=   {\rm const} + \frac{Q^2}{r^4}  = {\rm const} +\frac{F}2,\\
L_F(r) &= \frac{4Q_e^2}{r^2(\frac{12Q_e^2}{r^2}-\frac{4Q_e^2}{r^2})}=\frac12.
\end{align}    
\end{subequations}
And Maxwell electrodynamics is recovered, $L(F) \propto F $ and $L_{F}=$const.
\subsection{Birefringence in the NLE solutions}

In  nonlinear electrodynamics the self-field interaction modifies light trajectories and they are no longer the null geodesics of the geometric metric but are the null geodesics of the so called optical or effective metric $\bar{g}_{\mu \nu}$ \cite{Novello}. The wave number
${k}^\mu$ satisfies $\bar{k}^\mu\bar{\nabla}_\mu \bar{k}^\nu = 0$, where $\bar{\nabla}$ is the connection associated to the effective metric $\bar{g}_{\mu \nu}$ and the geodesics are given by the previous eqs. (\ref{upq}) changing the functions with the bar-functions $\bar{A},\bar{B}$ of $\bar{g}_{\mu \nu}$. \newline
In summary, due to the different photon polarization, the paths of luminal signals are the null geodesics of the effective metric $\bar{g}_{\mu \nu}$.
The twofold light cone, known as {\it birefringence},  arises by the two possibilities of propagation of photons in any NLED (except Born-Infeld).
Denoting by $k$ the null wave number in the geometric metric $g_{\mu \nu}$, and $\bar{k}$ the null wave number in the effective metric $\bar{g}_{\mu \nu}$, the two effective metrics whose null trajectories give place to birefringence are
\begin{subequations}
\begin{align}
& k^\mu g_{\mu \nu} k^\nu  =0, \\
& \bar{k}^\mu g_{\mu\nu}\bar{k}^\nu - \frac{L_{FF}}{L_F}\bar{k}_{ \nu}F^{\nu \mu} F_{\mu\xi}\bar{k}^{\xi} =0.
\end{align}
\label{keq}
\end{subequations}
For NLED with Lagrangian $L(F)$  one of the wave number is on the Maxwell cone, $k^\mu g_{\mu \nu} k^\nu = 0$.  And the other is along the modified cone, Eq. (\ref{keq}), whose second term determines the modifications of light trajectories compared with Maxwell's.

Since we have  considered only an electric field, the non vanishing component of the electromagnetic tensor is $F^{t r} = - F^{rt}$, and consider a wave number $\bar{k}^\mu=(k^t,k^r,k^\theta,k^\varphi)$ such that the second term in Eq.(\ref{keq}) can be rewritten as
\begin{equation*}
    \frac{L_{FF}}{L_F}k_{ \nu}F^{\nu \mu} F_{\mu\xi}k^{\;\xi} = \frac{L_{FF}}{L_F}\left(k_{ t}F^{t r} F_{rt}k^{t} + k_{ r}F^{r t} F_{tr}k^{r}\right) = \frac{L_{FF}}{L_F}( k_{ t}k^t + k_{ r}k^{r})F^{r t} F_{tr}
\end{equation*}
and the effective metric (\ref{keq}) can be written as
\begin{equation*}
k^\mu g_{\mu\nu}k^\nu - \frac{L_{FF}}{L_F}k_{ \nu}F^{\nu \mu} F_{\mu\xi}k^{\xi} = k^\mu g_{\mu\nu}k^\nu - \frac{L_{FF}}{L_F^3} \frac{Q_e^2}{AB \Xi^4}( k_{ t}k^t + k_{ r}k^{r}) =0,
\end{equation*}
where we have omitted the bar in $\bar{k}$.  
\newline
To measure the  deviations in the trajectories, inspired in  \cite{emedere}, we define the function $\mu(r)$ as
\begin{equation}
\mu(r) = \frac{L_{FF}}{L_F^3} \frac{Q_e^2}{AB \Xi^4}.
\label{mu_def}
\end{equation}
Then the effective metric (\ref{keq}) can be cast as
\begin{equation}
\bar{k}^\mu\bar{g}_{\mu\nu}\bar{k}^\nu =\bar{k}^\mu g_{\mu\nu}\bar{k}^\nu -\mu(r)\left[(\bar{k}^t)^2 + (\bar{k}^r)^2 \right] = 0
\end{equation}
where $\bar{g}_{tt}=-A(r)-\mu(r)=-\bar{A}(r)$, $\bar{g}_{rr}=B(r)-\mu(r)=\bar{B}(r)$.

In the weak field limit birefringence should disappear since in the Maxwell field light propagation does not depend on its polarization (electric field direction). Therefore we expect that $\mu(r)=0$ and $\bar{g}_{\mu \nu}= g_{\mu \nu}$ as $r$ approaches infinity.
This will be another test for the physically acceptable NLE matter.
\subsubsection{Birefringence in the linear  EM limit}

The function $\mu(r)$, which quantifies the deviation of photon propagation from the Maxwell light cone, must vanish at large distances or as the electromagnetic nonlinear contribution approaches zero. This condition guaranties that the causal structure of NLED continuously reduces to that of Maxwell electrodynamics. 

Analyzing the behavior of $\mu(r)$ for a general metric (\ref{spff}) with $A(r) B(r)=f(r)$ and $\Xi (r)$,
we arrive at an expression for $\mu(r)$ in terms of the metric functions, 
\begin{equation}
\mu(r)=  \frac{L_{FF}}{L_F^3} \frac{Q_e^2}{f \Xi^4} =  L_F\left(\frac{f'}{f} -\frac{h'}{h} \right) \left( \frac{ 2f  \Xi}{3f' \Xi + 4f  \Xi' -2f \frac{h'}{h} \Xi } \right)
\end{equation}
recalling that $f(r)=A(r) B(r)$ and we have defined
\begin{equation}
h(r) = \Xi^2 \left[ 2A''f\Xi^2 +4f^2 - 4Af(\Xi'^2 + \Xi'' \Xi) - A'f'\Xi^2  +2Af'\Xi \Xi'\right].    
\end{equation}
If $A(r) B(r)=f(r)=1$ it reduces to 

\begin{equation}
\mu (r) =   L_F\left(-\frac{h'}{h} \right) \left( \frac{ 2 \Xi}{4  \Xi' -2 \frac{h'}{h} \Xi } \right)
\end{equation}
and 
\begin{equation}
 h'/h =  \frac2{r} + \frac{ A'''r^2 +2A''r- 2A'}{ A''r^2 +2(1 - A)}.
\end{equation}
We remark the presence of a third degree derivation on the radial function $A(r)$, while the sources Eq.(\ref{VLLf}) involve a second degree derivation at most. The relevance of this fact lies in the form of the functions, it behaves as $A(r)\sim r^{-n}$, $n>0$ and the higher-order derivatives will be relevant.
If the metric is asymptotically RN, with $A(r) \approx 1- 2M/r + Q^2/r^2$ the quotient $h'/h \approx 0$ for $r>>1$ and 
the deviation parameter vanishes, as expected.
In the limits of $f(r)=1$ and $\Xi(r)=r$, 
the modified/effective metric is written as
\begin{equation}
\bar{g}_{\mu \nu} dx^{\mu} dx^{\nu}= -\left[A(r) +\frac{L_{FF}}{L_F^3} \frac{Q_e^2}{ r^4}\right]dt^2+ \left[A^{-1}(r) -\frac{L_{FF}}{L_F^3} \frac{Q_e^2}{ r^4}\right]dr^2 + r^2 d \Omega^2 ,
\label{eff}
\end{equation}
where $d \Omega^2= d\theta^2 + \sin^2\theta d\varphi^2 .$ While
birefringence is quantified by Eq. (\ref{mu_def}), in this case
\begin{equation}
\mu(r) = \frac{L_{FF}}{L_F^3} \frac{Q_e^2}{AB \Xi^4}  =  \frac{L_{FF}}{L_F^3} \frac{Q_e^2}{ r^4}.
\end{equation}

In order that the birefringence function $\mu(r)$ vanishes at infinity, $r \mapsto \infty$, the Lagrangian should behave as $L_{FF}/(L_{F})^3 \approx r^3$, i.e., the highest power of $L_{FF}/(L_{F})^3$ on the coordinate $r$ should be three or less, so that as $r$ approaches infinity, $\mu(r) \approx 0$.
If the explicit expression of the Lagrangian  $L(F)$, as a function of $F$, is not known, for the static and spherically symmetric metric with only one electric field, Eq.(\ref{el_field}), we can specify the quotient $L_{FF}/(L_{F})^3$, using the chain rule as
\begin{equation*}
L_{FF} = \frac{dL_F}{dF} = \frac{dL_F}{dr}\frac{dr}{dF} = \frac{dL_F}{dr}\left(\frac{dF}{dr}\right)^{-1};
\end{equation*}
using also the expression for $F$ in Eq. (\ref{el_field}).

Once the nonlinear electromagnetic Lagrangian is determined, the corresponding function $\mu (r)$ can be obtained straightforwardly, allowing us to construct the effective metric $\bar{g}_{\mu\nu}$. This, in turn, enables a systematic analysis of light propagation, the energy conditions, and jointly with the associated Komar mass, thereby providing a comprehensive assessment of the physical viability of each reconstructed model.

\section{Testing regular black hole and black bounce metrics.}\label{sect4}
The following examples illustrate the application of the previously established criteria to asses the physical acceptance of the proposed sources (scalar field and NLE matter). 
First,  we analyse the Hayward metric \cite{Hywrd}, proposed as a modification of the  Schwarzschild metric with $\Xi(r)=r$ and modifying the metric functions $A(r)=B(r)^{-1}$, introducing a new parameter to avoid the singularity at $r=0$. In the second subsection we address the black bounce metric (BB), represented by the Simpson-Visser metric (SV) \cite{SiVi} in which  $\Xi(r)= \sqrt{r^2+l^2}$ and the metric functions $A(r)=B(r)^{-1}$ are modified, including the parameter $l$  to avoid the singularity at $r=0$. Although both strategies seem analogous, the behaviour of the spacetimes as $r$ approaches the origin  is very different. While the Hayward metric approaches a regular de Sitter core, the Simpson-Visser (SV) metric  presents a regular throat or bouncing geometry governed by a regularization parameter, avoiding a core singularity by limiting the range of the radial coordinate. Moreover,  the topology of the solutions has a very different nature as well, and this is manifest, for instance, in the impossibility of introducing the cosmological constant to the SV spacetime, as we demonstrate in the last subsection. 

\subsection{Regular black holes with \texorpdfstring{$\Xi(r)=r$}{Xi(r)=r} }

Let us consider metrics of the form (\ref{spff}) with $\Xi(r)=r$.
In this case the curvature scalars, Eq. (\ref{R_Kret}) are
\begin{subequations}
\begin{align}
R &=-\frac{2 A'' A B r^2+4 A^2 B-4 A^2 B' r +4 A A' B r -A A' B' r^2 - \left(A'\right)^2B r^2 -4 A^2 B^2}{2 A^2 B^2 r^2},  \\
K &=\frac{{\left(-2A''AB +\left(A'\right)^2B + A'B'A \right)}^2}{4 A^4 B^4}+\frac{2  \left(A'\right)^2}{r A^2 B^2}+\frac{2 {\left(  B'\right)}^2}{r^2 B^4}+\frac{4 \left(B-1\right)^2}{r^4 B^2}.
\end{align}    
\end{subequations}
If additionally $A(r)=B(r)^{-1}$ then
\begin{align}
\mathit{R\,} & =-\frac{2 A''r^2 +4A+8A'r -4 }{2r ^2},\nonumber\\    
\mathit{K\,} & =\left(A'' \right)^2+ \frac{4\left(A' \right)^2}{r^2}+\frac{4\left(1-A \right)^2 }{r^4},    
\end{align}
that diverge at $r=0$. One way of  regularizing the corresponding metric is modifying $A(r)$ such that $(2A+ 4 A^{\prime}r-2) \approx r^2$ for $r >> 1$.

Turning to the energy conditions, the contraction $T_{\mu\nu}u^\mu u^\nu \ge0$ in WEC (\ref{EnerCon}), amounts to
\begin{equation}
\begin{split}
T_{\mu\nu}u^\mu u^\nu = &\frac{CA''r^2 - (B - 1)( C- 2m^2r^2))A }{2ABr^4} -\frac{ CA'^2}{4A^2Br^2}\\
&-\frac{ (CrAB' + 2((C -2m^2r^2)A - 2E^2r^2)B)A' + 2((CA -2E^2r^2)B'  }{4A^2B^2r^3}  \ge 0.
\end{split}
\end{equation}
If additionally  $A=B^{-1}$, we have
\begin{equation*}
T_{\mu\nu}u^\mu u^\nu = \frac{CA''r^2 + 2A'r^3m^2 - 2(A - 1)(C-m^2r^2 )}{2r^4} \ge 0.
\end{equation*}
Therefore, WEC is fulfilled if the condition
\begin{equation}
CA''r^2+2A' m^2 r^3-2 (A-1)(C-m^2 r^2) \ge 0,
\label{WEC_ineq}
\end{equation}
when applying the inequality we have to remember that $C \ge 0$  since it is the projection of the angular momentum $L$ on the symmetry axis.
\subsubsection{Hayward metric sourced by NLED}
\begin{figure}[H]
\centering
\includegraphics[width=10cm, height=6cm]{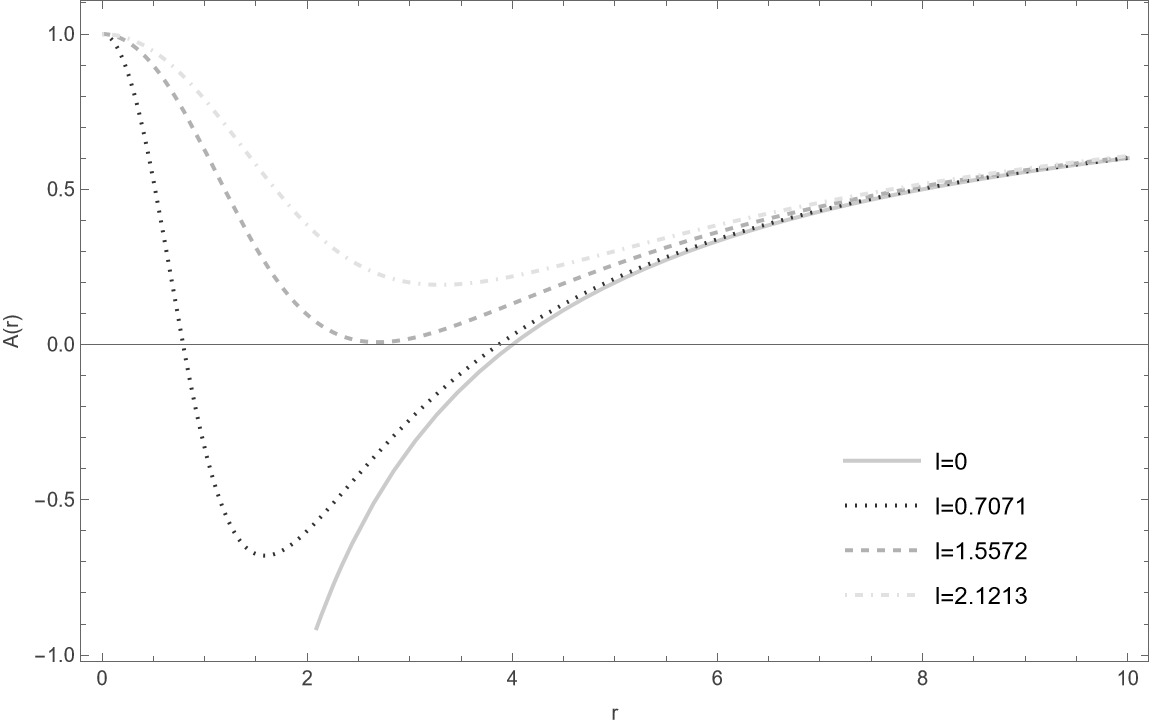}
\caption{The profile of the Hayward metric function $A(r)$, for different values 
of $l$; we assume $M=2$; increasing $l$ shifts the horizon to the origin. The values of $l$ were adjusted to present two, one, or no horizons. The Schwarzschild case is the solid line ($l=0$).}
\label{fig:bb}
\end{figure}

Specifically  we analyze the Hayward metric  \cite{Hywrd} given by
\begin{equation}
{ds}^2= -\left(1-\frac{2 M \,r^2}{2 l^2 M+r^3}\right) dt^2 + \left( 1-\frac{2 Mr^2}{2 l^2 M+r^{3}}\right)^{-1} dr^2 +r^2 \left( d\theta^2 + \sin^2\theta d\varphi^2 \right),
\label{Hwr}
\end{equation}
where $l$ is a parameter that encodes  the central energy density $3/8\pi l^2$,  assumed to be positive. In \cite{Molina} the parameter $l$  has been related to the magnetic charge of the BH $q_m$ as
\begin{equation}
q_m= \frac{(4M^2 l)^{3/2}}{2}.    
\end{equation}
The metric function $A(r)$ is shown in Fig.\ref{fig:bb} for different values of $l$. 
In our analysis we keep $l$ independent of the electromagnetic field.
The curvature invariants (\ref{R_Kret}) are
\begin{align}
R & =\frac{24 \left(4 l^2M-r^3\right) l^2 M^2}{\left(2 l^2 M+r^3\right)^3}, \nonumber\\
K & = \frac{48 M^2 \left(32 l^{8} M^{4}-16 l^{6} M^{3} r^{3}+72 l^{4} M^2 r^{6}-8 l^2 M \,r^{9}+r^{12}\right)}{\left(2 l^2 M+r^{3}\right)^{6}},    
\end{align}
that are finite at $r=0$.
The proposed source for this geometry, regarding  the scalar field,  turns out to be constant
\begin{equation*}
\Theta'(r) = 0,\quad
\frac{dV(r)}{dr} =0,
\end{equation*}
then, $\Theta(r)=$const and $V(r)=$const, which can be set to zero. 
The energy conditions WEC  Eq. (\ref{EnerCon}) amount to the inequality
\begin{equation}
12 l^2 M^2 \left( 3 Cr- m^2  (2l^2M+r^3) \right) \ge 0,    
\end{equation}
then it is easy to check that for massive particles it will always be fulfilled  if
$3 Cr- m^2  (2l^2M+r^3) \ge 0$.
For massless particles, this condition always holds since $3 Cr \ge 0$.
\newline
We may guess that the Komar mass is finite because the asymptotics (as $r>>1$) is Schwarzschild,
\begin{equation}
A(r)= 1- \frac{2M}{r} \left(1+ \frac{2l^2M}{r^3} \right)^{-1} \approx  1- \frac{2M}{r},  
\end{equation}
Indeed this is the case; the Komar's Mass condition Eqs. (\ref{KM1})-(\ref{Kmassrestr}) in this case reduces to 
\begin{equation*}
A(r)'\;r^2 = \frac{2Mr^3(r^3-2l^2M)}{(2 l^2 M+r^{3})^2} = 
2M \frac{\left( 1- \frac{2l^2M}{r^3} \right)}{\left( 1+ \frac{2l^2M}{r^3} \right)}, 
\end{equation*}
so at $r >> 1$ the Komar mass is constant.
\newline
While the NLE Lagrangian and invariant $F$ are given by
\begin{subequations}
\begin{align}
L(r) & =   -\frac{24M^2l^2(l^2M-r^3)}{(2l^2M+r^3)^3}= \frac{24M^2l^2 \left( 1-\frac{2l^2M}{r^3}\right)}{r^6 \left( 1+\frac{2l^2M}{r^3}\right)^3}, \\
L_F(r) &=  -\frac{Q^2(2l^2M+r^3)^3}{36r^7M^2l^2 } = \frac{Q^2 r^2 \left( 1+\frac{2l^2M}{r^3}\right)^3}{36M^2l^2},\\
F(r) &= -\frac{648r^{10}M^4l^4}{Q^2(2l^2M+r^3)^6} = -\frac{648M^4l^4}{Q^2r^8\left( 1+\frac{2l^2M}{r^3}\right)^6}.
\end{align}
\label{HaywNLE}
\end{subequations}

 The corresponding electromagnetic Lagrangian and its derivative w.r.t. $F$ do not behave well for $r>>1$; from Eqs. (\ref{HaywNLE}),
\begin{equation*}
\begin{split}
L(r) \approx 0, \quad L_F(r) & \approx r^2, \quad F(r) \approx 0.
\end{split}
\end{equation*}
We highlight the absence of a consistent weak-field limit.
Turning now to light trajectories for the test of birefringence, we find that
the modified or effective  metric Eq. (\ref{eff}), whose null geodesics are the light trajectories, is
\begin{align}
\bar{g}_{\mu \nu} dx^{\mu} dx^{\nu}& = -\left(1-\frac{2 M \,r^2}{2 l^2 M+r^3}  +\frac{7 l^2 M-r^{3}}{5l^2 M-2 r^3}\right) dt^2 \nonumber\\
& + \left( \frac{2l^2 M+r^3}{2 l^2 M - 2Mr^2+r^3} - \frac{7 l^2 M-r^3}{5l^2 M-2 r^3}\right) dr^2 +r^2 d \Omega^2,   
\end{align}
with $d \Omega^2= d\theta^2 + \sin^2\theta d\varphi^2$.
The birefringence function $\mu(r)$ turns out to be
\begin{equation}
\mu(r)  =\frac{7 l^2 M-r^{3}}{5l^2 M-2 r^3} = \frac{\frac{7 l^2 M}{r^3}-1}{\frac{5 l^2 M}{r^3}-2}.
\label{muHayw}
\end{equation}
Taking the limit $r>>1$ in Eq. (\ref{muHayw}) we find $\mu=1/2$, that is, birefringence does not disappear.
\newline
To conclude, we have seen that the Hayward metric with a NLE $L(F)$ source requires a relationship of the electric charge $Q$ with $l$, otherwise the charge's origin is unjustified. On the other hand,  the solution does not correctly  behave for large distances ($r >> 1$). That is evident from the asymptotic limit of $L_F(r) \approx r^2$ and the nonvanishing birefringence.

This behaviour of regular, electrically charged black holes is consistent with what is presented in \cite{Bukulic}. Particularly in \cite{Bronnikov2001}, it has been shown that when $L(F)$ has a Maxwell asymptotic, ($L \approx F$, $L_F \approx $ const) then the Maxwell-Faraday equations do not admit  a static spherically symmetric solution with a regular center and a nonzero electric charge. But the case with a BH with only magnetic charge $q_m$ can be 
consistently constructed \cite{Molina}, (see also \cite{Eloy}).
\subsection{Black Bounce with  \texorpdfstring{ $\Xi(r)=\sqrt{r^2+Q^2}$ }{} }
Another kind of approach to regularize a given spacetime is known as  black bounce. We may think of this as a volume exclusion that  prevents divergence at $r=0$. 
These spacetimes are characterized by Lorentz symmetry breaking (LSB) that is measured by the parameter $l$. These metrics can be sourced by  scalar and NLE fields, such that it is  precisely the scalar field that supports the bounce through a phantom scalar field. 

\begin{figure}[H]
\centering
\includegraphics[width=10cm, height=6cm]{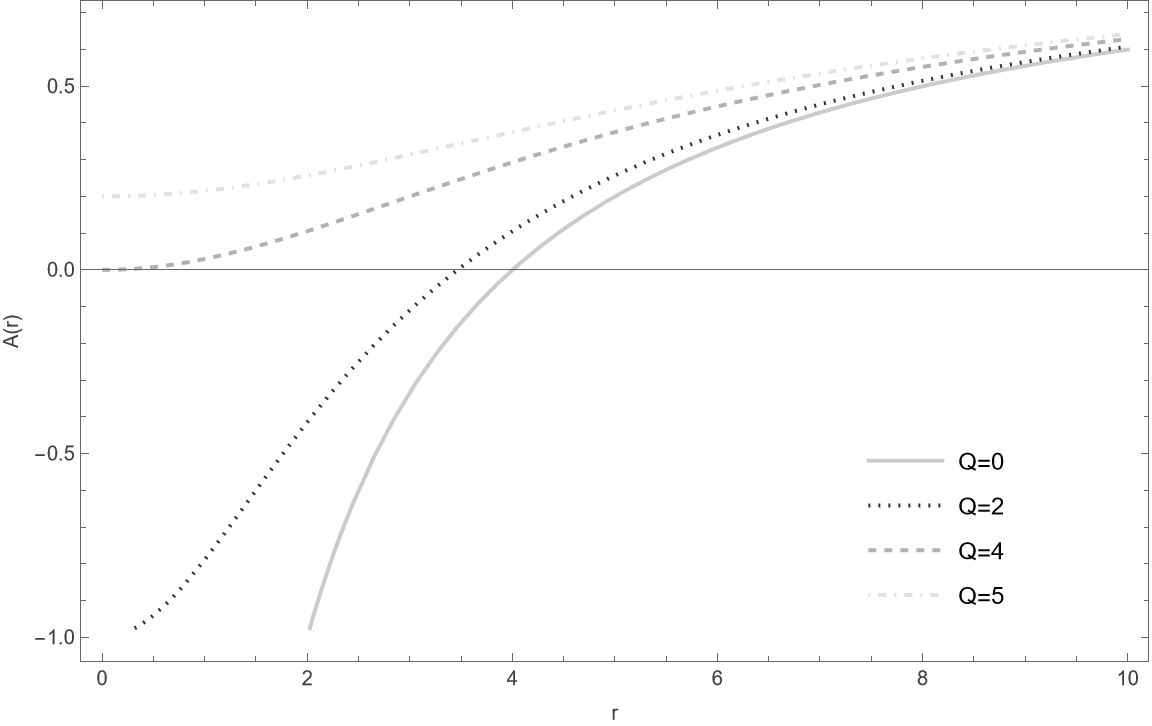}
\caption{The metric function $A(r)$ for the Simpson-Visser case, with $M=2$ for different $Q$s.  For $Q=2$ it is a regular black hole; for $Q=4$ there is an extreme black bounce; for $Q=5$ it is a traversable wormhole. For reference we include Schwarzschild as the solid line  ($Q=0$).}
\label{fig:b}
 \end{figure}

We consider the Simpson-Visser metric \cite{SiVi}  (SV)  as an example of black bounce (BB) metrics
\begin{equation}
\mathit{\,ds}^2= -\left(1-\frac{2 M }{\sqrt{Q^2+r^2}}\right) \mathit{\,d} \,t^{\mathit{2\,}}+\frac{\mathit{\,d} \,r^{\mathit{2\,}}}{1-\frac{2 M }{\sqrt{Q^2+r^2}}}+\Xi(r)^2 \left( d\theta^2 + \sin^2\theta d\varphi^2\right),
\end{equation}
the areal function is $\Xi(r) = \sqrt{r^2+Q^2}$ and 
the parameter that regularizes can be considered related to the electric charge $Q$ of the NLE field. The metric function $A(r)$ is shown in Fig.\ref{fig:b} for different values of $Q$. 
The curvature invariants (\ref{R_Kret}) reduce to
\begin{equation*}
\begin{split}
R&=\frac{2 \left(3 M-\sqrt{Q^2+r^2}\right) Q^2}{\left(Q^2+r^2\right)^{\frac{5}2}}, \\
K&=\frac{4 \left(8 M \left(-Q^4+Q^2 r^2\right) \sqrt{Q^2+r^2}+3 Q^{6}+3 \left(3 M^2+r^2\right) Q^4-12 M^2 Q^2 r^2+12 r^4 M^2\right)}{\left(Q^2+r^2\right)^5},
\end{split}
\end{equation*}
that are regular at $r=0$. The singularity at $\Xi =0 $ has been removed by introducing $Q$. 

We now turn to the analysis of  the fields. The scalar field and scalar potential are  
\begin{subequations}
\begin{align}
\Theta(r)& = \frac1{\sqrt{-\epsilon}} \tan^{-1}\left({\frac{r}{Q}}\right),  \\
V(r) &= \frac{4MQ^2}{5(Q^2+r^2)^{5/2}},
\end{align}
\end{subequations}
although the scalar field is phantom ( $\epsilon > 0$ ), the potential associated to the scalar field turns out to be real; this source has also been explorer in \cite{BroWa}.
\newline
\newline
The energy conditions WEC and NEC Eq.(\ref{EnerCon})  reduce, respectively, to the inequalities
\begin{equation*}
  T_{\mu\nu}u^\mu u^\nu =-\left(\left(m^2 +2 E^2\right)\left( Q^2 +r^2 \right)-2 C\right) \sqrt{Q^2+r^2}-C M\ge 0,
\end{equation*}
\begin{equation*}
T_{\mu\nu}u^\mu u^\nu =-2\left( E^2\left( Q^2 +r^2 \right)- C\right) \sqrt{Q^2+r^2}-C M\ge 0,
\end{equation*}
WEC does not seem likely to be fulfilled. However NEC is always violated. This criterion would be enough to discard this source as physically admissible, however the violation of NEC is usually attached to quantum effects. 

The finiteness of Komar's Mass for large distances is fulfilled. The condition
\begin{equation*}
 g^{t t}\frac{g^{r r}}2   g_{tt, r} \Xi(r)^2 = {\rm const}, 
\end{equation*}
reduces to
\begin{equation}
A(r)_{,r}\;(Q^2+r^2) = \frac{4Mr}{(Q^2+r^2)^{1/2}} = \frac{4M}{(1+ Q^2/r^2)^{1/2}}, 
\end{equation}
that for $r >> 1$ is constant. In this case the global mass is well defined.

To give a definitive  assessment  we run the other tests to check the viability of 
the NLED.
\newline

The NLED Lagrangian, $L_F(r)$ and  the invariant   $F$ are given, respectively, by \cite{Rodriges}, 
\begin{subequations}
\begin{align}
L (r)&=  \frac{6MQ^2}{5(Q^2+r^2)^{5/2}} =   \frac{6MQ^2}{5r^5(1+ Q^2/r^2)^{5/2}},\\
L_F (r)& = -\frac{3M}{\sqrt{Q^2+r^2}} = -\frac{3M}{r \sqrt{1+ Q^2/r^2}},\\
F(r) &= -\frac{-Q^2}{18M^2(Q^2+r^2)} = -\frac{-Q^2}{18M^2 r^2 (1+ Q^2/r^2)}.
\end{align}
\end{subequations}

The behaviour as $r >> 1$ turns out to be correct,
\begin{equation*}
\begin{split}
L(r) \approx 0, \quad L_F(r) & \approx 0, \quad F(r) \approx 0.
\end{split}
\end{equation*}
Finally, regarding the birefringence test, we have that
the effective metric is given by
\begin{equation}
\bar{g}_{\mu \nu} dx^{\mu} dx^{\nu} = \left(\frac{2 M }{\sqrt{Q^2+r^2}}\right) dt^2+ \left(\frac{2\sqrt{Q^2+r^2}-2M}{\sqrt{Q^2+r^2}}\right) dr^2+(r^2+Q^2) \left( d\theta^2 + \sin^2\theta d\varphi^2\right),
\end{equation}
and the null geodesics deviation parameter $\mu(r)$  is
\begin{equation}
\mu(r)= - \frac{(Q^2 + r^2)^2}{(f \Xi^4)}= -1,    
\end{equation}
where we considered $\Xi^2=r^2+Q^2$. Therefore  birefringence does not disappear.
\newline
\newline
We note again that the sourcing for a given model is not unique, see, for instance, \cite{BroWa} where the black bounce is sourced with the same scalar field but the nonlinear electromagnetic field differs, cf. Eq.  (\ref{VLLf}) with
Eqs. (18-20) in \cite{BroWa}

In summary, the SV metric sourced by the scalar and NLED fields does not satisfy NEC nor does the birefringence disappear at large distances.

At this stage, we have shown that the most widely used approaches for constructing regular spacetimes do not necessarily satisfy all the physical consistency requirements proposed in this work. This observation motivates the search for a more conservative construction, which we present in the following example.
\subsection{NLE generalization of Reissner-Nordstr{\"o}m}
We consider the metric (\ref{spff}) with $A(r)=B^{-1}(r)$, corresponding to the  Reissner--Nordstr{\"o}m metric plus an initially arbitrary function $N(r)$,
\begin{equation*}
A(r) = 1 -\frac{2M}{r}+\frac{Q_e^2}{r^2} + N(r),
\end{equation*}
where $M$ is the mass and $Q_e$ is the electric charge of the BH.
It is known that the Reissner-Nordstr{\"o}m metric is the only static, spherically symmetric and asymptotically flat solution of the Einstein-Maxwell equations, see \cite{Heusler}. 
If we impose that $N(r) \approx r^{-2}$ at infinity then asymptotic flatness is preserved. In this case, the presence of $N(r)$ modifies the right-hand side of the Einstein equations, implying that a source, in addition to Maxwell matter, is required; it turns out that the source can be a nonlinear electromagnetic field derived from the Lagrangian,
\begin{equation*}
\begin{split}
L(r)&=  \frac{Q_e^2}{r^4}+ \frac{N' }{r} + \frac{N''}2, \\
L_F(r) &= -\frac{2Q_e^2}{N''r^4 -2Nr^2+4Q_e^2}
\end{split}
\end{equation*}
The energy conditions (\ref{EnerCon}) are
\begin{equation*}
T_{\mu\nu}u^\mu u^\nu   = Q_e^2\frac{(2C-m^2r^2)}{r^6}+ \frac{CN''r^4+2N' m^2r^5+2Nr^2(m^2r^2-C)}{2r^6} \ge 0;
\end{equation*}
assuming that $m^2r^2>2C\ge0$,  WEC amounts to
\begin{equation*}
  CN''r^4+2N' m^2r^5+2Nr^2(m^2r^2-C)\ge 0,
\end{equation*}
while NEC becomes
\begin{equation*}
N''r^2\ge2N,
\end{equation*}
while, the deviation parameter $\mu(r)$ is
\begin{equation*}
\mu(r)= \frac{r^2 \left(N''' r^{3}+4 N'' r^2-2 N' r-4 N\right)}{N''' r^{5}+2 N'' r^{4}-2 N' r^{3}-8 Q_{e}^2};
\end{equation*}
\newline
clearly it is the introduction of an additional function $N(r)$  what produces  birefringence. A particular case is $N(r)= Q_e^2 \zeta r$, where $\zeta$ is a NLE parameter \cite{BrGa}. The new metric function is given by  
\begin{equation*}
A(r) = 1 -\frac{2M}{r} + \frac{Q_e^2}{r^2}(1+\zeta r^3).
\end{equation*}
This metric is a solution to the Einstein equations sourced by a nonlinear electromagnetic (NLE) field described by
\begin{equation*}
\begin{split}
L(r) & = \frac{Q_e^2}{r^4} \left\{ 1 +  \zeta r^3 \right\},\\
L_F(r) &= \frac1{\zeta r^3-2},  \\
F(r) & =- \frac{  Q_e^2}{2r^4} \left[ \zeta r^3 - 2\right]^2,\\
\mu(r)&= \frac{3 \zeta  r^{3}}{\zeta  r^{3}+4}.
\end{split}
\end{equation*}
It is easy to see that as the NLE parameter vanishes, $\zeta \mapsto 0$, RN is recovered and the correct behaviour is achieved.
With this example we have shown that there is no problem in sourcing a static spherically symmetric BH with NLED. However, we  have not succeed in avoiding the singularity.

\section{Incompatibility of BB geometry and the cosmological constant}\label{sect5}

There is a  limitation concerning the Komar construction, which is meaningful only for asymptotically flat spacetimes. Then, it is not generally applicable in cases asymptotic flatness fails. This observation naturally suggests considering a non-asymptotically flat geometry.

As we mentioned before, the two analyzed models differ both in their behaviour at the center and asymptotically. The Hayward metric has been generalized to include the cosmological constant 
\cite{Nascimento2025}. However, introducing a cosmological constant to the black bounce geometry is not possible, as we show in what follows, and the structure of the radial function $\Xi(r)= \sqrt{r^2+ Q^2}$ in the BB is the key for this impossibility, in contrast to the $\Xi(r)=r$ in the Hayward case. 

In order to show that the cosmological constant is incompatible with BB geometry, we propose the  modified metric accordingly,
\begin{equation}
ds^2 = -(A(r)+\Lambda f_\Lambda(r))dt^2+ \frac{dr^2}{A(r)+\Lambda f_\Lambda(r)} + \Xi(r)^2 \left( d\theta^2 + \sin^2\theta d\varphi^2\right),
\label{Lspff1}
\end{equation}
where $A(r)$ and $\Xi(r)$ are arbitrary functions on the radial coordinate $r$. The new function $f_\Lambda(r)$ should be determined from the Einstein equations. The matter Lagrangian is  given by (\ref{VLLf}), nonlinear electrodynamics minimally coupled with a scalar field. We are also assume that $B(r)=A(r)^{-1}$.
\newline
The Einstein equations are  
\begin{equation}
G_{\mu\nu} = R_{\mu\nu} - \frac12g_{\mu\nu}R = T_{\mu\nu}= (T^{\Theta}_{\mu \nu} + T^{EM}_{\mu\nu} -\Lambda g_{\mu \nu}).
 \end{equation}
Considering that NLE and the scalar field satisfy the Einstein equations, we just need to match the functions $f_\Lambda$ and $\Xi (r)$ with $\Lambda$. Defining
\begin{equation*}
E_{\mu \nu} = G_{\mu \nu}-(T^{\Theta}_{\mu \nu} + T^{EM}_{\mu\nu} -\Lambda g_{\mu \nu}),    
\end{equation*}
the novanishing components amount to
\begin{align}
E_{tt} &= E_{rr}= \frac{\Lambda\left(\Xi\Xi'f'_\Lambda+\Xi\Xi''f_\Lambda+(\Xi')^2f_\Lambda-\Xi^2\right)}{\Xi^2}:= \frac{\Lambda Z_1}{\Xi^2},\nonumber\\
E_{\theta\theta}& = E_{\varphi\varphi} = \frac{\Lambda\left(f_\Lambda''\Xi+2\Xi'f_\Lambda'-2\Xi \right)}{2\Xi}:= \frac{\Lambda Z_2}{2 \Xi }.
\label{Es}
\end{align}
Therefore, to fulfil the Einstein equations ($E_{\mu \nu}=0$), we need to find $f_\Lambda$ and $\Xi (r)$ such that $Z_1=0$ and $Z_2=0$.

Writing $Z_1$ as  
\begin{equation*}
Z_1[\Xi,f_\Lambda]= (\Xi'\Xi f_\Lambda)' - \Xi^2  :=0,    
\end{equation*}
then
\begin{equation*}
(\Xi'\Xi f_\Lambda)' - \Xi^2  :=0 \rightarrow (\Xi'\Xi f_\Lambda)' = 
\frac{d}{dr}(\Xi'\Xi f_\Lambda) = \Xi^2, 
\end{equation*}
and we can solve for $f_\Lambda(r)$ as
\begin{equation}
f_\Lambda(r)=\frac1{\Xi'(r)\Xi(r)}\int\Xi^2(r)dr,
\end{equation}
and $f_\Lambda$ can be integrated once $\Xi(r)$ is known. 

Alternatively to solving  $Z_2=0$, we can use the relation

\begin{equation}
Z_1'= Z_{3} + \Xi^{\prime} Z_2,   
\end{equation}
with
\begin{equation*}
Z_3:= (\Xi\Xi''f_\Lambda)' + \Xi''\Xi f'_\Lambda + 2\Xi''\Xi'f_\Lambda.    
\end{equation*}
Such that instead of solving directly $Z_2=0$,
the solution to $E_{\mu \nu}=0$ can be obtained by demanding that
\begin{equation*}
Z_3[\Xi,f_\Lambda] :=0,
\end{equation*}
besides the previous solution $Z_2=0$.
Equation $Z_3[\Xi,f_\Lambda] :=0$ has a trivial solution  $\Xi(r) =r $, and then  integrating for $f_\Lambda(r)$ we obtain $f_\Lambda(r)=r^2/3$.
\newline
On the other hand if we try a general $\Xi(r)$ of the BB form
\begin{equation}
\Xi(r)=(r^n+l^n)^{1/n}, 
\label{genXi}
\end{equation}
substituting into $Z_2$ we obtain
\begin{equation}
Z_2= \left(\frac{n-1}{r} \right) (r^{n}+l^{n})^{1/n} \left\{ -2l^{n}+ n(r^{n}+l^{n})   {}_2F_1 \left[1, \frac{3+n}{n}, 1+ \frac1{n}; -\frac{r^{n}}{l^{n}} \right] \right\},
\end{equation}
that is zero only if $n=1$  in  which case we recover $\Xi= r+l$, that can be rescaled as $\Xi=r$. 
Alternatively,
recalling that the condition $Z_2=0$ is equivalent to $E_{\theta\theta} = E_{\varphi\varphi}=0$, substituting $\Xi(r)$ from (\ref{genXi}) into Eq. (\ref{Es}), we obtain
\begin{equation*}
E_{\theta\theta} = E_{\varphi\varphi} =\frac{\Lambda l^n (n-1)}{2r^{n+1}} \left( \left[ \int(r^n+l^n)^{2/n}dr \right](r^n+l^n)^{-2/n}n-2r \right).
\end{equation*}
Since the term in round brackets cannot be zero, the unique solution is $n=1$, and then we back to the case $\Xi(r)=r$.

Therefore, we have demonstrated that the black bounce geometry, with  $\Xi(r)=(r^n+l^n)^{1/n}, \quad n \ne 1$ in the model sourced by  NLE  and a scalar field. In \cite{Bblambda} it is presented a charged black bounce with $\Xi(r)=(r^n+l^n)^{1/n}$ and in that case the model 
admits a cosmological constant.
\section{Conclusions}\label{sect6}
In this work, we have investigated the physical viability of the nonlinear electromagnetic Lagrangian $L(F)$, depending on the electromagnetic invariant $F$ and minimally coupled to a scalar field $\Theta$ with a self-interaction potential $V(\Theta)$, as a matter source for static and spherically symmetric regular black-hole geometries. Although it is possible to reconstruct a nonlinear electromagnetic Lagrangian that ensures consistency between a prescribed geometry and the matter sector through Einstein's equations, mathematical consistency alone does not guarantee the physical viability of the resulting model. Therefore, in addition to examining the standard energy conditions, we have introduced further consistency requirements to assess the physical behavior of the reconstructed nonlinear electrodynamics.

A first restriction arises from the global properties of the spacetime, particularly the Komar mass. Since its standard construction requires an asymptotically flat geometry, we require the metric functions to admit a well-defined Komar mass whenever this framework is employed. This provides an additional criterion for assessing the admissibility of the reconstructed geometries, beyond their local curvature properties and energy conditions.

The second requirement concerns the recovery of Maxwell electrodynamics in the appropriate linear limit. We have examined two representative regularization approaches: the black-bounce construction and the modification of the radial metric functions. Our analysis reveals that, although these procedures allow us to construct mathematically consistent matter sources, they do not necessarily yield a well-defined Maxwellian limit. In particular, when the corresponding geometry approaches its linear counterpart, namely the Schwarzschild or Reissner–Nordstr{\"o}m solution, nonlinear electromagnetic effects must vanish accordingly. This requirement can be directly assessed through the behaviour of the function $\mu(r)$, which characterizes the deviation of photon propagation from the Maxwell light cone. Among the examples considered, only the last construction satisfies this consistency requirement, whereas the other two retain nonlinear effects in the linear limit.

To extend the analysis beyond asymptotically flat spacetimes, we have also considered the introduction of a cosmological constant (dS-AdS). In this setting, the Komar construction is replaced by conserved charges defined with respect to the AdS asymptotic structure. This extension allows us to investigate the consistency requirements in a broader class of backgrounds, although it introduces additional restrictions on the admissible form of the areal function $\Xi(r)$. In particular, we find that the black-bounce prescription is not compatible with the dS-AdS generalization.

Overall, our results show that the geometric regularity of a spacetime and the mathematical consistency of its reconstructed matter sector are not, by themselves, sufficient to establish its physical viability. Additional requirements, particularly the appropriate definition of global charges, the recovery of the Maxwell limit and the disappearance of spurious nonlinear effects (birefringence), provide complementary criteria for distinguishing physically meaningful nonlinear electrodynamics models from merely mathematical reconstructions.

\textbf{Acknowledgments}
The work of ASA has been sponsored by Conahcyt-Mexico (SECIHTI) through the Ph. D.  scholarship No. 839787; NB acknowledges financial support from Conahcyt-Mexico (SECIHTI) through the project CBF2023-2024-811.

{\bf Data Availability Statement}. This manuscript has no associated data or the data will not be deposited. [Authors’ comment: Data sharing is not applicable since no data has been generated.]

\begin{appendices}
\section{NLE geodesic deviation function \texorpdfstring{$\mu(r)$}{} in the linear limit}\label{secA}
\begin{equation*}
 \begin{split}
        \frac{dL_F}{dx} &= -\frac{d}{dx}\left(\frac{4f Q_e^2}{\Xi^2 \left[ 2A''f\Xi^2 +4f^2 - 4Af(\Xi'^2 + \Xi'' \Xi) - A'f'\Xi^2  +2Af'\Xi \Xi'\right] }\right) =- \frac{d}{dx} \left( \frac{4f Q_e^2}{h(r)} \right)\\
        &= - \frac{4f' Q_e^2}{h} + \frac{4f Q_e^2 h'}{h^2} = L_F\left(\frac{f'}{f} -\frac{h'}{h} \right)
 \end{split}
\end{equation*}
We denote $h(r) = \Xi^2 \left[ 2A''f\Xi^2 +4f^2 - 4Af(\Xi'^2 + \Xi'' \Xi) - A'f'\Xi^2  +2Af'\Xi \Xi'\right] = \Xi^2 \left[ 2A''f\Xi^2 +4f^2 - 4Af(\Xi'^2 + \Xi'' \Xi) + f'C_1(r)\right]$. For notational simplicity, we group together the coefficients multiplying $f'$. These contributions vanish upon evaluating the linear limit and therefore do not affect the final result.
\begin{equation*}
    \frac{dF}{dx} = \frac{d}{dx}\left(  - \frac{ Q_e^2}{2f L_F^2 \Xi^4}  \right) = \left(  - \frac{ Q_e^2}{(2f L_F^2 \Xi^4)^2} (2f L_F^2 \Xi^4)'  \right) 
\end{equation*}
thus
\begin{equation*}
    \mu (r) =  \frac{L_{FF}}{L_F^3} \frac{Q_e^2}{f \Xi^4} =  L_F\left(\frac{f'}{f} -\frac{h'}{h} \right) \left(  - \frac{ Q_e^2}{(2f L_F^2 \Xi^4)^2} (2f L_F^2 \Xi^4)'  \right)^{-1} \frac{Q_e^2}{L_F^3f \Xi^4} = - \left(\frac{f'}{f} -\frac{h'}{h} \right) \left(   \frac{ 2f L_F^2 \Xi^4}{(f L_F^2 \Xi^4)'}   \right) 
\end{equation*}
we check the factor
\begin{equation*}
    \frac{ 2f L_F^2 \Xi^4}{(f L_F^2 \Xi^4)'}   =  \frac{ 2f  \Xi}{f' \Xi + 4f  \Xi' + 2f \left(\frac{f'}{f} -\frac{h'}{h} \right) \Xi }  =  \frac{ 2f  \Xi}{3f' \Xi + 4f  \Xi' -2f \frac{h'}{h} \Xi } 
\end{equation*}
In the limit $f'\rightarrow 0$, we expect $h(r)$ to exhibit a similar behaviour.
\begin{equation*}
    h' = h \frac{2\Xi'}{\Xi} + \Xi^2 \left[ 2A'''f\Xi^2 +4A''f\Xi\Xi'- 4A'f(\Xi'^2 + \Xi'' \Xi) - 4A'f(\Xi'^2 + \Xi'' \Xi)' + f'C_2(r) + f''C_1(r)\right]
\end{equation*}
finally
\begin{equation*}
 h'/h = \frac{2\Xi'}{\Xi} + \frac{ 2A'''f\Xi^2 +4A''f\Xi\Xi'- 4A'f(\Xi'^2 + \Xi'' \Xi) - 4A'f(\Xi'^2 + \Xi'' \Xi)' + f'C_2(r) + f''C_1(r) }{ 2A''f\Xi^2 +4f^2 - 4Af(\Xi'^2 + \Xi'' \Xi) + f'C_1(r)}
\end{equation*}
in the limit
\begin{equation*}
 h'/h = \frac2{r} + \frac{ 2A'''fr^2 +4A''fr- 4A'f}{ 2A''fr^2 +4f^2 - 4Af} = \frac2{r} + \frac{ 2A'''r^2 +4A''r- 4A'}{ 2A''r^2 +4f - 4A}
\end{equation*}
In the RN case; $A'= 2M/r^2 -2Q^2/r^3$, $A''= -4M/r^3 +6Q^2/r^4$, $A'''= 12M/r^4 -24Q^2/r^5$
\begin{equation*}
    2A''r^2 +4f - 4A = 2(-4M/r^3 +6Q^2/r^4)r^2 +4f -4 (1-2M/r+Q^2/r^2) = 8Q^2/r^2
\end{equation*}
\begin{equation*}
  2A'''r^2 +4A''r- 4A' = 2(12M/r^4 -24Q^2/r^5)r^2   +4(-4M/r^3 +6Q^2/r^4)r -4(2M/r^2 -2Q^2/r^3) = -16Q^2/r^3
\end{equation*}
The deviation parameter vanishes, as is expected.
\end{appendices}
\bibliographystyle{unsrt}
 
\end{document}